\documentclass{svproc}
\usepackage[utf8]{inputenc}

\usepackage{url}

\usepackage[sectionbib]{natbib}
\bibpunct{(}{)}{;}{a}{}{,}%
\usepackage{graphicx}
\usepackage{amsmath,amssymb}
\usepackage{multirow}
\usepackage{longtable}

\usepackage[b5paper]{geometry}
\begin{document}
	\mainmatter              
	\title{The high-speed CMOS camera for photometry: \\ development, optimization and experimental evaluation}
	\titlerunning{The high-speed CMOS camera for photometry}  
	%
	\author{ Afanasieva~I. \and Murzin~V. \and Ardilanov~V.  \and \\ Ivaschenko~N. \and Pritychenko~M.}
	\authorrunning{Afanasieva et al.} 
	%
	\tocauthor{Afanasieva~I., Ardilanov~V., Murzin~V., Ivaschenko~N., and Pritychenko~M.}
	\institute{Special Astrophysical Observatory, Russian Academy of Sciences, \\ Nizhnij Arkhyz, Russia,\\
		\email{riv@sao.ru},\\ WWW home page:
		\texttt{https://www.sao.ru/hq/adlab/}
		}
	\maketitle

\begin{abstract}
We have developed a large-area, high-speed, low-noise CMOS camera based on on the GSENSE6060BSI detector with backside illumination. To perform photometry of astronomical objects, the device features high sensitivity and a wide dynamic range. An autocorrelation analysis of the video data was carried out, and the video channel gain was refined. The readout modes have been optimized for long-exposure photometry.
\end{abstract}

The Special Astrophysical Observatory of the Russian Academy of Sciences (SAO RAS) has extensive experience in scientific research on the application of matrix solid-state photodetectors in astronomical imaging techniques, as well as in the development, manufacturing, and operation of imaging systems based on CCD and CMOS detectors~\citep{1}. As large-format scientific-grade CCD detectors from foreign manufacturers are unavailable, russian detector system manufacturers are turning to CMOS counterparts produced by GPixel Inc (China).

A recent trend in the development of imaging systems based on large-format CMOS detectors is the creation of imaging systems with improved photometric accuracy. Photometric methods require a large detector format, a large pixel size, and low readout noise. CMOS detectors of the GSENSE family possess these qualities. In particular, the GSENSE6060BSI model (format $6K\times6K$ pixels, pixel size 10~$\mu$m) features low readout noise of 3--4~$e^-$ and a wide spectral range (200--1040 nm). The backside-illuminated (BSI) detector provides a quantum efficiency of over 95\% at the sensitivity peak at a wavelength of 580 nm.

At the SAO RAS, a high-speed (11 frames/s) imaging system based on the GSENSE6060BSI has been developed~\citep{2}. This work is devoted to the study of the photometric characteristics of the camera and the optimization of the imaging system operating modes to achieve the best possible performance in photometric observations.

Since astronomical objects span a wide range of brightness, the CMOS camera implements a high dynamic range (HDR) mode that extends the usable range for photometry of faint objects in the presence of bright ones. A dynamic range of 90 dB is achieved by simultaneously reading out the detector through two 12-bit video channels --- high gain (HG) and low gain (LG) --- and merging them into a single 16-bit frame. The HG channel provides low readout noise for faint objects, while the LG channel preserves unsaturated information for bright objects, with the composite frame retaining detail across the full brightness range. The optimized merging algorithm ensures linearity of the ``light-signal'' transfer characteristic without discontinuities in gain and variance at the transition between the video channels. The implemented algorithm has no analogues among cameras from other manufacturers available in Russia, achieving a channel nonlinearity of 0.68\% and a low readout noise level (3.05~$e^-$).

A CMOS controller must provide not only the minimum possible readout noise but also high stability of the video channel transfer characteristic under conditions of large ambient temperature variations at the telescope. The transfer characteristic is represented by the video channel conversion gain, the so-called system conversion factor. The conversion gain is used in almost all calculations to obtain true values of the photon flux and affects the estimates of other quantities that depend on it, such as readout noise and dark current. Usually, the gain is calculated using the photon transfer curve (PTC) equation \citep{3}.

CMOS detectors, especially of the BSI type, are affected by interpixel capacitance (IPC)~\citep{4}, a phenomenon arising from coupling between the capacitances of neighboring pixels as they accumulate charge. As a result, the linear slope of the PTC decreases, leading to an overestimation of the gain. IPC reduces the apparent variance in flat-field images, leading to an overestimation of the conversion gain if not corrected.

To refine the conversion gain in all modes (HG, LG, HDR), a two-dimensional spatial autocorrelation analysis of flat-field images was performed~\citep{4}. Pixel-to-pixel correlation is quantified by a correction factor $\phi$, which is the sum of the correlation coefficients $R_{n,m}$~\citep{4}. If the signals of neighboring pixels are uncorrelated, then $\phi = 1$. The measured values of the correction factor in various modes for the GSENSE6060BSI are: $\phi_{HG} = 1.03$; $\phi_{LG} = 1.2$; $\phi_{HDR} = 1.1$.

The camera , equipped with a gas-filled optical head, cools the detector to an operating temperature of $-40^\circ C$. For photometric methods, the stability of the video channel transfer characteristic is important. We have found a significant dependence of the video channel gain on the detector temperature --- $0.32\%/^\circ C$. To achieve the required accuracy, the controller stabilizes the detector temperature within $\pm 0.1^\circ C$, and the gain instability does not exceed 0.064\%.

To reduce dark current during long exposures, the following modes are implemented in the controller: lowering the pixel supply voltage and a low-power mode of the output amplifiers. These modes make it possible to achieve a dark current during integration of 0.1--0.2~$e^-/pix/s$ at exposures up to 100 s. However, during frame readout for 0.09 s, the output amplifiers are switched on --- this leads to a sharp increase in dark current to 20~$e^-/pix/s$, which gives an additional dark charge of 2~$e^-/pix$.

As part of ongoing work at the SAO RAS, a vacuum camera is being developed with detector cooling to an operating temperature of $-55$ to $-60^\circ C$, which will allow further minimization of dark current and increase the effective integration time from tens to hundreds of seconds.

\end{document}